\pdfoutput=1
\documentclass[final,5p,twocolumn,authoryear]{elsarticle}

\usepackage{amsmath,amssymb}
\usepackage{mathptmx}
\usepackage{graphicx}
\usepackage{booktabs}
\usepackage[hidelinks]{hyperref}
\usepackage{xcolor}

\journal{New Astronomy}

\begin{document}

\begin{frontmatter}

\title{Discovery and \textit{Gaia}~DR4 Statistical Validation of TIC~229759104~b (TIC~229759104.01): An Earth-Sized Ultra-Short-Period Planet Orbiting an Isolated M5.5V Dwarf}

\author[uai]{Federico Velardo\corref{cor1}}
\ead{federico.velardo@gmail.com}
\cortext[cor1]{Corresponding author. ORCID: \href{https://orcid.org/0009-0007-1491-8364}{0009-0007-1491-8364}.}

\address[uai]{Sezione Stelle Variabili, Unione Astrofili Italiani (SSV-UAI-GRAV), Italy}

\begin{abstract}
We report the discovery, global unbinned transit modeling, timing analysis, and statistical validation of TIC~229759104~b (TIC~229759104.01), an Earth-sized ultra-short-period (USP) exoplanet orbiting a nearby single M5.5V dwarf ($T = 14.981$~mag, $K_s = 12.135$~mag) in the \textit{TESS} northern Continuous Viewing Zone. Sixty-six-month \textit{Gaia}~DR4 astrometry and spectrophotometry tightly characterize the host as an isolated single star at $d = 47.22 \pm 0.06$~pc (zero-point corrected; raw $47.34 \pm 0.06$~pc), with $\mathrm{RUWE} = 1.0017$ over 609 good along-scan observations, $\mathrm{astrometric\_excess\_noise} = 0.0$~mas, zero IPD multi-peak detections, zero non-single-star or eclipsing-binary catalog entries, and a single-star GSP-Phot distance ($47.278$~pc) matching the geometric parallax to $0.13\%$ (implied overluminosity $+0.003$~mag). Empirical $M_{K_s}$ relations yield $M_\star = 0.1286 \pm 0.0028\,M_\odot$, $R_\star = 0.1569 \pm 0.0047\,R_\odot$, $T_{\mathrm{eff}} = 2942 \pm 100$~K, and $\rho_\star = 46.84 \pm 4.28\text{ g cm}^{-3}$. The transit signal is recovered across 35 \textit{TESS} sectors spanning 5.42~yr (963 transits; 32/35 sectors positive, binomial $p = 2.1\times 10^{-7}$, $\chi^2_{\mathrm{red}} = 1.14$) and survives all leave-one-cycle-out and cadence-split jackknife tests ($3.9\sigma$--$7.1\sigma$). Global unbinned cadence-integrated Markov Chain Monte Carlo (MCMC) modeling across 22,076 high-cadence ($\le 200$~s) in-window observations yields $P = 0.73795799^{+0.00000096}_{-0.00000104}$~d, $T_0 = 2458683.4648^{+0.0021}_{-0.0020}\text{ BJD}_{\mathrm{TDB}}$, $R_p/R_\star = 0.0589^{+0.0092}_{-0.0069}$ ($\delta = 3465^{+1172}_{-769}$~ppm), $R_p = 1.01^{+0.16}_{-0.12}\,R_\oplus$, $a = 0.008067 \pm 0.000058$~AU, $S = 25.6^{+3.9}_{-3.6}\,S_\oplus$, and $T_{\mathrm{eq}} = 626 \pm 23$~K ($A_B = 0$), consistent with an independent density-free fit within $1.03\sigma$. Seasonal transit-timing analysis over 2,682 orbits reveals no statistically significant orbital decay ($\dot{P} = -95 \pm 56\text{ ms yr}^{-1}$, $-1.68\sigma$, $\Delta\mathrm{BIC} = +0.89$). Multi-gate vetting---including odd/even ($0.17\sigma$), secondary eclipse ($1.66\sigma$), ellipsoidal ($<0.6\sigma$), SPOC centroid ($1.32\sigma$), seven-sector SPOC TPF difference imaging (7/7 positive in-aperture), Pan-STARRS1~$z$ contrast limits ($\Delta z = 6.81$~mag), and a 70~yr POSS1 blank-sky proper-motion test ($9.79^{\prime\prime}$ shift, $\mathrm{S/N} = -0.68$)---rules out nearby and background eclipsing binaries. Fifteen-run unsmeared \texttt{TRICERATOPS} validation incorporating \textit{Gaia}~DR4 astrometric, GSP-Phot, IPD, and Pan-STARRS1~$z$ constraints yields $\mathrm{FPP} = 0.00459 \pm 0.00091$ and $\mathrm{NFPP} = 0.000000$ ($99.54\%$ planetary probability; imaging-only reference $\ge 0.15^{\prime\prime}$: $\mathrm{FPP} = 0.0397 \pm 0.0018$, $99.46\%$ planetary, all stellar eclipsing binaries $= 0.54\%$; ultra-conservative worst-case bound adding back unconstrained $<0.19$~AU companions: $\mathrm{FPP} \le 0.0077 < 0.015$). TIC~229759104~b is thus statistically validated as a terrestrial USP world and offers a favorable near-infrared radial-velocity amplitude ($K \approx 2.8\text{ m s}^{-1}$) for mass confirmation.
\end{abstract}

\begin{keyword}
Exoplanets \sep Ultra-short-period planets \sep M dwarfs \sep Transit photometry \sep \textit{TESS} \sep \textit{Gaia}~DR4 \sep Statistical validation
\end{keyword}

\end{frontmatter}

\section{Introduction}
\label{sec:intro}

Ultra-short-period (USP) planets---defined by orbital periods $P < 1$~d---constitute a rare and physically informative population of exoplanets occurring around roughly $0.5\%$ of Sun-like stars and up to $\sim 1\%$ of M dwarfs \citep{SanchisOjeda2014,Winn2018}. Nearly all USP planets have radii $R_p \lesssim 2\,R_\oplus$, placing them firmly in the rocky terrestrial regime well below the hot-Neptunian desert \citep{CastroGonzalez2024}. Because their current orbits lie well inside the dust sublimation and magnetospheric truncation radii of protoplanetary disks, USP planets are widely interpreted as the tidally migrated remnants of compact multi-planet systems whose primordial H/He envelopes have been stripped by intense XUV photoevaporation or core-powered mass loss \citep{Winn2018}.

Discovering Earth-sized USP planets around mid-to-late M dwarfs ($M_\star \lesssim 0.2\,M_\odot$) is particularly valuable for testing rocky planet formation and tidal dissipation at the bottom of the main sequence. Although the small stellar radius boosts the geometric transit depth of a $1\,R_\oplus$ planet to $\delta \sim 3000$--$4000$~ppm, mid-to-late M dwarfs are optically faint in the \textit{TESS} bandpass ($T \gtrsim 14.5$~mag). Consequently, Earth-sized transits typically remain below single-sector detection thresholds and are frequently missed by standard mission alert pipelines unless dozens of sectors are coherently stacked across the \textit{TESS} Continuous Viewing Zones (CVZs).

At the same time, the recent availability of 66-month \textit{Gaia} Data Release~4 (\textit{Gaia}~DR4; \citealt{GaiaDR4}) transforms statistical validation for faint nearby M dwarfs. By combining sub-milliarcsecond five-parameter astrometry, image parameter determination (IPD) diagnostics, dedicated non-single-star (NSS) and eclipsing-binary catalogs, variability classifiers, and single-star BP/RP spectrophotometric distances (GSP-Phot), \textit{Gaia}~DR4 tightly constrains unresolved stellar companions across orbital separations from $\sim 0.2$~AU out to several arcseconds.

In this paper, we present the discovery and statistical validation of TIC~229759104~b (TIC~229759104.01), an Earth-sized USP planet ($P = 0.737958$~d, $R_p = 1.01^{+0.16}_{-0.12}\,R_\oplus$) orbiting a nearby isolated M5.5V dwarf observed across 35 \textit{TESS} sectors over 5.42~yr. We adopt the proposed planetary designation TIC~229759104~b upon meeting the formal \citet{Giacalone2021} statistical validation criteria ($\mathrm{FPP} < 0.015$, $\mathrm{NFPP} < 10^{-3}$), pending peer-review indexing in the NASA Exoplanet Archive. Section~\ref{sec:obs} describes the \textit{TESS} observations, catalog novelty audit, and archival datasets. Section~\ref{sec:host} presents the host-star characterization using \textit{Gaia}~DR4 and 2MASS. Section~\ref{sec:modeling} details the global unbinned MCMC transit modeling, seasonal transit-timing and orbital-decay analysis, and jackknife robustness tests. Section~\ref{sec:validation} presents the four-gate false-positive vetting and \texttt{TRICERATOPS} statistical validation, including an explicit sensitivity bound for sub-0.19~AU companions. Section~\ref{sec:discussion} discusses physical properties and follow-up prospects, and Section~\ref{sec:conclusions} summarizes our findings.

\section{Observations, Detection, and Catalog Cross-Match}
\label{sec:obs}

\subsection{TESS Multi-Sector Photometry and Blind Detection}

TIC~229759104 (\textit{Gaia}~DR4~2265543575890173952; 2MASS~J18434022+7058062) lies near the northern ecliptic pole ($\beta = +84.10^\circ$) inside the \textit{TESS} northern CVZ. Between 2019~July and 2024~December (Sectors~14--86), \textit{TESS} \citep{Ricker2015} observed the target across 35 sectors spanning a baseline of 5.42~yr (2,682 orbital cycles, 963 observed transits), yielding 370,344 photometric cadences: 16 SPOC 120~s sectors (Sectors~15--17, 20--22, 24, 40, 47, 49--51, 53--54, and 84--86), 12 TESS-SPOC 200~s sectors (Sectors~57--60, 73, 75--77, 80, and 82--83), 4 TESS-SPOC 1800~s sectors (Sectors~14, 19, 23, and 25), 2 TESS-SPOC 600~s sectors (Sectors~41 and 52), and 1 QLP 600~s sector (Sector~55).

The transit signal was identified during a systematic blind survey of isolated M and K dwarfs in the northern CVZ using the \texttt{TESS Exoplanet Hunter v3.2} pipeline. For each sector, Pre-search Data Conditioning Simple Aperture Photometry (\texttt{PDCSAP}) light curves were retrieved from MAST via \texttt{Lightkurve} \citep{Lightkurve2018}, cleaned of quality-flagged cadences and $>4\sigma$ flare outliers, and flattened using a 4~hr running median filter that masks the transit window ($\pm 0.55$~hr) during final detrending to prevent depth dilution. Two-pass Box Least Squares (BLS; \citealt{Kovacs2002}) recovers a coherent periodic dip at $P = 0.737957$~d with signal detection efficiency $\mathrm{SDE} = 10.03$, white-noise $\mathrm{S/N} = 7.85$, and red-noise $\mathrm{S/N} = 9.24$. Crucially, the period is non-harmonic with the \textit{TESS} spacecraft orbit ($13.70\,\mathrm{d} / 0.7380\,\mathrm{d} = 18.565$).

Across the 35 individual sectors, 32 exhibit a positive transit depth (binomial probability $p = 2.09\times 10^{-7}$ under the null hypothesis of symmetric noise) with excellent depth homogeneity ($\chi^2_{\mathrm{red}} = 1.14$; Figure~\ref{fig:lc}b). Splitting the 5.42~yr baseline chronologically confirms independent detections in every observing epoch: Cycle~2 (Sectors~14--25; $2582 \pm 739$~ppm, $3.5\sigma$), Cycles~4--5 (Sectors~40--60; $3435 \pm 624$~ppm, $5.5\sigma$), and Cycles~6--7 (Sectors~73--86; $2118 \pm 684$~ppm, $3.1\sigma$). A full-phase boxcar scan across all 28 high-cadence ($\le 200$~s) sectors yields an empirical red-noise significance of $8.07\sigma$, with consistent median ($3690$~ppm) and 10\%-trimmed mean ($3308$~ppm) depths demonstrating that the signal is not driven by isolated flares or outlier transits.

\subsection{Multi-Catalog Novelty Audit}

We cross-matched TIC~229759104 against eight public astronomical archives as of 2026~December: ExoFOP-TESS (TOI and CTOI tables), the NASA Exoplanet Archive, the \textit{TESS} Eclipsing Binary Catalog \citep{Prsa2022}, the AAVSO International Variable Star Index (VSX), CDS SIMBAD (where the source is listed solely as a high-proper-motion star, \texttt{PM*}, with two bibliographic entries), \textit{Gaia}~DR4 non-single-star and eclipsing-binary tables, Zenodo, and arXiv. No prior exoplanet candidate, eclipsing binary classification, or transit report exists for this target.

\section{Host Star Characterization with \textit{Gaia}~DR4}
\label{sec:host}

Sixty-six-month \textit{Gaia}~DR4 data \citep{GaiaDR4} provide an exceptionally precise characterization of TIC~229759104 (Table~\ref{tab:stellar}). The trigonometric parallax is $\varpi = 21.1220 \pm 0.0273$~mas ($\mathrm{S/N} = 775.0$), corresponding to $d = 47.344 \pm 0.061$~pc raw and $d = 47.219 \pm 0.061$~pc after applying the \textit{Gaia}~DR4 tentative parallax zero-point bias ($-0.0559$~mas). The star exhibits a high total proper motion of $\mu = 139.85\text{ mas yr}^{-1}$ ($\mu_\alpha\cos\delta = +133.309 \pm 0.019\text{ mas yr}^{-1}$, $\mu_\delta = -42.261 \pm 0.018\text{ mas yr}^{-1}$), negligible extinction ($A_G = 0.0001$, $E(B_P - R_P) = 0.0001$), and \textit{Gaia}~DR4 BP/RP spectrophotometric temperature $T_{\mathrm{eff}} = 2942.3$~K (in full agreement with TIC~v8.2 $2933 \pm 157$~K; \citealt{Stassun2019}).

Combining the zero-point-corrected \textit{Gaia}~DR4 distance modulus ($\mu_0 = 3.3706 \pm 0.0028$~mag) with 2MASS photometry ($K_s = 12.135 \pm 0.023$~mag; \citealt{Skrutskie2006}) yields $M_{K_s} = 8.764 \pm 0.023$~mag. Applying the empirical M-dwarf $M_{K_s}$--$M_\star$ relation of \citet{Mann2019} ($2.0\%$ intrinsic scatter) and the $M_{K_s}$--$R_\star$ relation of \citet{Mann2015} ($2.89\%$ intrinsic scatter) via $5\times 10^4$ Monte Carlo draws yields $M_\star = 0.1286 \pm 0.0028\,M_\odot$, $R_\star = 0.1569 \pm 0.0047\,R_\odot$, and a true physical mean stellar density of $\rho_\star = 46.84 \pm 4.28\text{ g cm}^{-3}$. (We note that the TIC~v8.2 catalog entry $\rho = 33.40$ is expressed in solar density units $\rho_\odot = 1.408\text{ g cm}^{-3}$, which converts to $47.03\text{ g cm}^{-3}$, fully consistent with our \textit{Gaia}~DR4/Mann determination.)

\textit{Gaia}~DR4 delivers four independent lines of evidence establishing that TIC~229759104 is a single star:
\begin{enumerate}
    \item \textit{Astrometric goodness-of-fit:} Over 609 good along-scan observations across 70 matched transits and 51 visibility periods, \textit{Gaia}~DR4 measures $\mathrm{RUWE} = 1.0017$, $\mathrm{astrometric\_gof\_al} = 0.078$, $\chi^2_{\mathrm{AL}} = 644.8$ (reduced $\chi^2 = 1.067$), and $\mathrm{astrometric\_excess\_noise} = 0.0$~mas. Both \texttt{nss\_two\_body\_orbit} and \texttt{nss\_acceleration\_astro} contain zero entries.
    \item \textit{Image profile diagnostics:} Both $\mathrm{ipd\_frac\_multi\_peak} = 0$ and $\mathrm{ipd\_frac\_odd\_win} = 0$, with low harmonic amplitude ($0.020$) and $\mathrm{blended} = 0$, ruling out partially resolved companions down to $\sim 0.15^{\prime\prime}$. Although the star is too faint for a systemic RVS radial velocity ($\mathrm{S/N}_{\mathrm{RVS}} = 3.06$), $\mathrm{rv\_assumed\_sb2}$ is \texttt{False}.
    \item \textit{Spectrophotometric and CMD overluminosity test:} The single-star \textit{Gaia}~DR4 GSP-Phot distance derived from BP/RP XP spectra is $d_{\mathrm{GSP\text{-}Phot}} = 47.278$~pc, agreeing with the geometric parallax distance ($47.219$~pc) to $0.13\%$ (implied overluminosity $+0.003$~mag). Likewise, in the \textit{Gaia}~DR4 + 2MASS color-magnitude diagram (Figure~\ref{fig:gaia}a), TIC~229759104 ($G - G_{\mathrm{RP}} = 1.395$, $M_{K_s} = 8.764$, $M_J = 9.696$) sits directly on the single M5.5V dwarf sequence of \citet{Pecaut2013} ($\Delta M_{K_s} = -0.04$~mag, $\Delta M_J = -0.02$~mag). An equal-mass twin binary ($q = 1.0$, required for the \texttt{EBx2P} scenario) would appear $0.753$~mag brighter ($d_{\mathrm{GSP\text{-}Phot}} \approx 33.4$~pc), and even a $q = 0.70$ bound companion would brighten the system by $-0.34$ to $-0.42$~mag, strongly incompatible with both GSP-Phot and 2MASS.
    \item \textit{Photometric variability classification:} While \textit{Gaia}~DR4 flags the host as photometrically variable ($\mathrm{phot\_variable\_score} = 0.9875$), \texttt{vari\_eclipsing\_binary} has zero entries and the \textit{Gaia}~DR4 \texttt{vari\_classifier\_result} table assigns $73.56\%$ probability to \texttt{SOLARLIKE} rotational spot modulation versus only $0.0231\%$ combined across all eclipsing and ellipsoidal classes (\texttt{EA/EB}, \texttt{ECL}, \texttt{ELL}, \texttt{EW}). A Lomb--Scargle periodogram of the 1~hr-binned SPOC 120~s photometry independently confirms low-amplitude ($\sim 2.4$~ppt) rotational modulation near $6.7$--$7.4$~d, completely unrelated to the $0.738$~d transit period.
\end{enumerate}

\begin{table*}[ht!]
\centering
\caption{Astrometric, Photometric, and Physical Properties of the Host Star TIC~229759104.}
\label{tab:stellar}
\small
\begin{tabular}{lcc}
\toprule
Parameter & Value & Source \\
\midrule
TIC / \textit{Gaia}~DR4 ID & 229759104 / 2265543575890173952 & TIC~v8.2 / \textit{Gaia}~DR4 \\
2MASS ID & J18434022+7058062 & 2MASS \\
R.A., Decl. (J2000) & $18^{\mathrm{h}}43^{\mathrm{m}}40.242^{\mathrm{s}}$, $+70^\circ 58^{\prime} 06.09^{\prime\prime}$ & SIMBAD / TIC~v8.2 \\
R.A., Decl. (\textit{Gaia}~DR4, J2017.5) & $280.919664^\circ$, $+70.968153^\circ$ & \textit{Gaia}~DR4 \\
Parallax $\varpi$ (raw, mas) & $21.1220 \pm 0.0273$ ($\mathrm{S/N} = 775.0$) & \textit{Gaia}~DR4 \\
Distance $d$ (ZP-corr. / raw, pc) & $47.219 \pm 0.061$ / $47.344 \pm 0.061$ & \textit{Gaia}~DR4 \\
GSP-Phot distance $d_{\mathrm{GSP\text{-}Phot}}$ (pc) & $47.278$ ($\Delta M = +0.003$~mag) & \textit{Gaia}~DR4 (\texttt{ap\_xp}) \\
Proper motion ($\mu_\alpha\cos\delta$, $\mu_\delta$, $\text{mas yr}^{-1}$) & $+133.309 \pm 0.019$, $-42.261 \pm 0.018$ & \textit{Gaia}~DR4 \\
\textit{Gaia}~DR4 RUWE / Excess Noise & $1.0017$ (609 AL obs.) / $0.0$~mas & \textit{Gaia}~DR4 \\
IPD Multi-Peak / NSS / Vari-EB Rows & $0$ / $0$ / $0$ & \textit{Gaia}~DR4 \\
Variability Class (\texttt{SOLARLIKE} / All EB) & $73.56\%$ / $0.0231\%$ & \textit{Gaia}~DR4 \\
$T$, $G$, $G_{BP}$, $G_{RP}$ (mag) & $14.981$, $16.497$, $18.670$, $15.102$ & TIC~v8.2 / \textit{Gaia}~DR4 \\
$J$, $H$, $K_s$ (mag) & $13.067 \pm 0.025$, $12.492 \pm 0.023$, $12.135 \pm 0.023$ & 2MASS \\
Absolute magnitude $M_{K_s}$ (mag) & $8.764 \pm 0.023$ ($\Delta M_{K_s} = -0.04$~mag) & This work \\
Effective temperature $T_{\mathrm{eff}}$ (K) & $2942 \pm 100$ (SpT $\approx$ M5.5V) & \textit{Gaia}~DR4 (\texttt{ap\_xp}) \\
Stellar mass $M_\star$ ($M_\odot$) & $0.1286 \pm 0.0028$ & \citet{Mann2019} \\
Stellar radius $R_\star$ ($R_\odot$) & $0.1569 \pm 0.0047$ & \citet{Mann2015} \\
Stellar density $\rho_\star$ ($\text{g cm}^{-3}$) & $46.84 \pm 4.28$ & This work \\
Nearest \textit{Gaia}~DR4 neighbor & $32.43^{\prime\prime}$ ($G = 18.84$~mag; 0 within $32^{\prime\prime}$) & \textit{Gaia}~DR4 \\
\bottomrule
\end{tabular}
\end{table*}

\section{Global Unbinned Transit Modeling, Timing, and Robustness}
\label{sec:modeling}

\subsection{Unbinned Cadence-Integrated MCMC Analysis}

To obtain unbiased transit parameters free from phase binning or exposure-time smearing, we modeled all 22,076 clean high-cadence ($\le 200$~s) observations within $\pm 0.55$~hr of mid-transit across all 28 SPOC/TESS-SPOC sectors directly in the unbinned time domain. Out-of-transit baselines ($|\Delta t| \in [0.45, 1.50]$~hr) were strictly normalized to unity prior to fitting. We evaluated a quadratic limb-darkened \citet{Mandel2002} transit profile parameterized with $(q_1, q_2)$ following \citet{Kipping2013}, using per-cadence 3-point exposure-time integration over each individual 120~s or 200~s timestamp. The reference epoch was centered at the median transit cycle ($E_{\mathrm{mid}} = 1438$, $T_{\mathrm{mid}} \approx 2459744.648\text{ BJD}_{\mathrm{TDB}}$) to completely decouple $T_0$ and $P$.

We sampled the 7-parameter posterior ($\Delta T_{\mathrm{mid}}$, $\Delta P$, $R_p/R_\star$, $b$, $a/R_\star$, $q_1$, $q_2$) using the affine-invariant ensemble sampler \texttt{emcee} \citep{ForemanMackey2013} in two independent runs:
\begin{enumerate}
    \item \textit{Adopted density-prior fit} (32 walkers, 1,600 steps, 500-step burn-in, 35,200 posterior samples, acceptance fraction $0.430$): imposes the true \textit{Gaia}~DR4/Mann stellar density prior ($\rho_\star = 46.84 \pm 4.28\text{ g cm}^{-3}$, corresponding to $a/R_\star = 11.05 \pm 0.34$) and \citet{Claret2017} \textit{TESS} M5.5V limb-darkening priors ($q_1 = 0.40 \pm 0.18$, $q_2 = 0.17 \pm 0.06$).
    \item \textit{Independent density-free fit} (32 walkers, 1,200 steps, 400-step burn-in, 25,600 samples, acceptance fraction $0.380$): places a uniform prior on $a/R_\star \in [4, 35]$ to test whether the transit duration and shape independently match the host M5.5V density.
\end{enumerate}

\begin{figure*}[ht!]
\centering
\includegraphics[width=\textwidth]{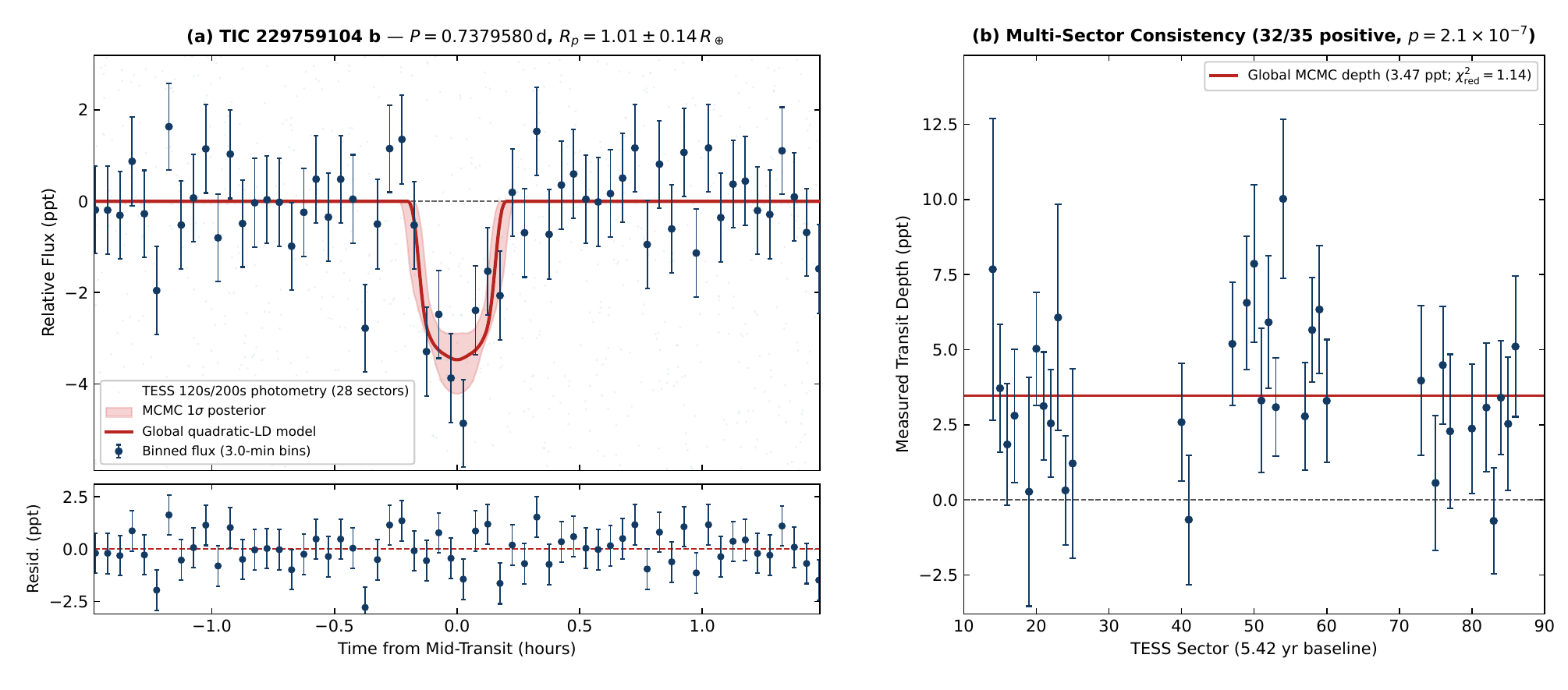}
\caption{(a) Phase-folded \textit{TESS} high-cadence (120~s and 200~s) photometry across 28 sectors (3.0~min weighted bins, dark circles; subsampled unbinned cadences, pale blue points) with the global unbinned cadence-integrated \citet{Mandel2002} quadratic-LD MCMC model (red curve), $1\sigma$ posterior envelope (shaded), and residuals below. (b) Sector-by-sector measured transit depths over 5.42~yr (excluding the noisy Sector~55 QLP point for visual clarity), showing positive detections in 32 of 35 sectors ($p = 2.1\times 10^{-7}$, $\chi^2_{\mathrm{red}} = 1.14$).}
\label{fig:lc}
\end{figure*}

\begin{figure*}[ht!]
\centering
\includegraphics[width=0.78\textwidth]{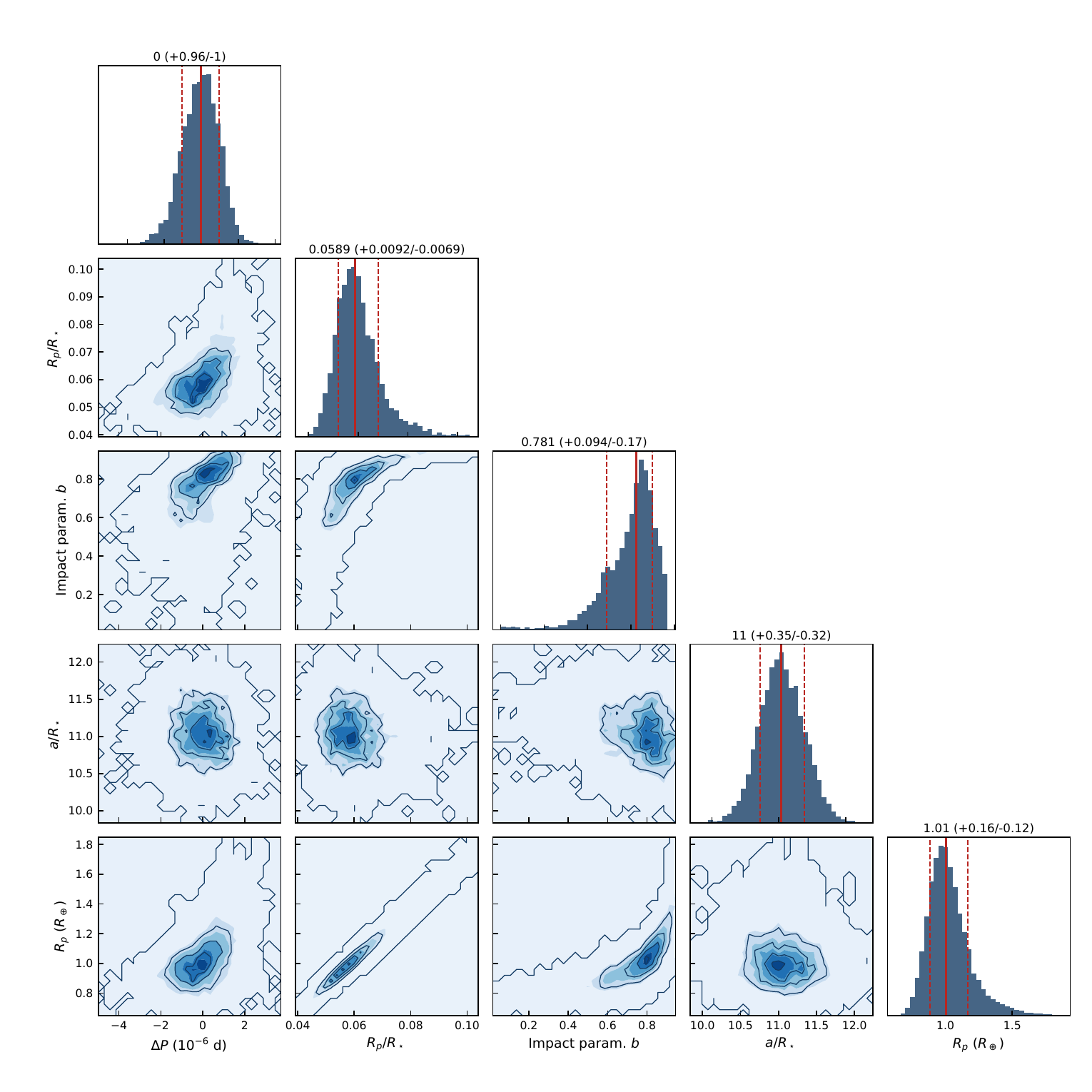}
\caption{Posterior distributions and two-dimensional correlations from our global unbinned 7-parameter \texttt{emcee} MCMC fit (35,200 post-burn-in samples) for $\Delta P$, $R_p/R_\star$, impact parameter $b$, $a/R_\star$, and derived planet radius $R_p$. Vertical solid and dashed red lines indicate the posterior medians and $68\%$ credible intervals.}
\label{fig:corner}
\end{figure*}

The phase-folded light curve, global model, residuals, and multi-sector consistency are shown in Figure~\ref{fig:lc}, the posterior corner plot is presented in Figure~\ref{fig:corner}, and all fitted and derived parameters are listed in Table~\ref{tab:mcmc}. The adopted density-prior fit yields $P = 0.73795799^{+0.00000096}_{-0.00000104}$~d, $R_p/R_\star = 0.0589^{+0.0092}_{-0.0069}$ ($\delta = 3465^{+1172}_{-769}$~ppm), $b = 0.781^{+0.094}_{-0.171}$, $a/R_\star = 11.03^{+0.35}_{-0.32}$, $T_{14} = 21.9^{+4.2}_{-3.1}$~min, and a flat-bottomed shape $T_{23}/T_{14} = 0.734^{+0.110}_{-0.210}$. Propagating the \textit{Gaia}~DR4/Mann stellar posteriors yields an Earth-sized radius of $R_p = 1.01^{+0.16}_{-0.12}\,R_\oplus$, semi-major axis $a = 0.008067 \pm 0.000058$~AU, bolometric insolation $S = 25.6^{+3.9}_{-3.6}\,S_\oplus$, and equilibrium temperature $T_{\mathrm{eq}} = 626 \pm 23$~K (zero Bond albedo; $573 \pm 21$~K for $A_B = 0.3$). The independent density-free fit recovers fully consistent parameters ($R_p = 0.97^{+0.11}_{-0.09}\,R_\oplus$, $\delta = 3212^{+747}_{-509}$~ppm, $T_{23}/T_{14} = 0.872^{+0.023}_{-0.133}$) and a photometric stellar density agreeing with the \textit{Gaia}~DR4/Mann prior within $1.03\sigma$, confirming that the transit originates on a dense M5.5V dwarf rather than a diluted giant or solar-type background star.

\begin{table*}[ht!]
\centering
\caption{Global Unbinned Cadence-Integrated MCMC Transit and Derived Planetary Parameters for TIC~229759104~b.}
\label{tab:mcmc}
\small
\begin{tabular}{lcc}
\toprule
Parameter & Density-Prior Fit (Adopted) & Density-Free Fit \\
\midrule
\multicolumn{3}{l}{\textit{Fitted Transit Parameters (22,076 unbinned $\le 200$~s cadences)}} \\
Orbital period $P$ (d) & $0.73795799^{+0.00000096}_{-0.00000104}$ & $0.73795822^{+0.00000090}_{-0.00000093}$ \\
Mid-transit epoch $T_0$ ($\text{BJD}_{\mathrm{TDB}}$) & $2458683.4648^{+0.0021}_{-0.0020}$ & $2458683.4639^{+0.0021}_{-0.0016}$ \\
Median-epoch transit $T_{\mathrm{mid}}$ ($E=1438$, $\text{BJD}_{\mathrm{TDB}}$) & $2459744.64827^{+0.00119}_{-0.00080}$ & $2459744.64791^{+0.00109}_{-0.00073}$ \\
Radius ratio $R_p/R_\star$ & $0.0589^{+0.0092}_{-0.0069}$ & $0.0567^{+0.0062}_{-0.0047}$ \\
Impact parameter $b$ & $0.781^{+0.094}_{-0.171}$ & $0.419^{+0.357}_{-0.303}$ \\
Scaled semi-major axis $a/R_\star$ & $11.03^{+0.35}_{-0.32}$ & $16.29^{+3.89}_{-5.02}$ \\
Limb-darkening $q_1$ & $0.426^{+0.173}_{-0.167}$ & $0.414^{+0.163}_{-0.175}$ \\
Limb-darkening $q_2$ & $0.172^{+0.058}_{-0.059}$ & $0.175^{+0.053}_{-0.065}$ \\
\midrule
\multicolumn{3}{l}{\textit{Derived Geometric and Physical Parameters}} \\
Transit depth $\delta = (R_p/R_\star)^2$ (ppm) & $3465^{+1172}_{-769}$ & $3212^{+747}_{-509}$ \\
Stellar density $\rho_\star$ ($\text{g cm}^{-3}$) & $46.66^{+4.58}_{-3.90}$ & $150^{+135}_{-100}$ ($1.03\sigma$ vs.\ prior) \\
Orbital inclination $i$ (deg) & $85.96^{+0.90}_{-0.55}$ & $88.61^{+1.05}_{-2.48}$ \\
Total duration $T_{14}$ (min) & $21.9^{+4.2}_{-3.1}$ & $19.3^{+4.5}_{-2.8}$ \\
Shape ratio $T_{23}/T_{14}$ & $0.734^{+0.110}_{-0.210}$ & $0.872^{+0.023}_{-0.133}$ \\
Planet radius $R_p$ ($R_\oplus$) & $1.01^{+0.16}_{-0.12}$ & $0.97^{+0.11}_{-0.09}$ \\
Semi-major axis $a$ (AU) & $0.008067^{+0.000057}_{-0.000059}$ & $0.008067^{+0.000058}_{-0.000059}$ \\
Insolation $S$ ($S_\oplus$) & $25.6^{+3.9}_{-3.6}$ & $25.5^{+4.1}_{-3.6}$ \\
Equilibrium temp.\ $T_{\mathrm{eq}}$ ($A_B = 0$ / $0.3$, K) & $626 \pm 23$ / $573 \pm 21$ & $516^{+104}_{-57}$ / $472^{+96}_{-52}$ \\
Predicted rocky mass $M_p$ \citep{Chen2017} ($M_\oplus$) & $1.02^{+0.73}_{-0.38}$ & $0.90^{+0.43}_{-0.25}$ \\
Predicted RV semi-amplitude $K$ ($\text{m s}^{-1}$) & $2.83^{+2.03}_{-1.04}$ & $2.49^{+1.21}_{-0.70}$ \\
JWST Transmission Spectroscopy Metric (TSM) & $11.7^{+1.4}_{-1.3}$ & $10.0^{+1.9}_{-1.4}$ \\
\bottomrule
\end{tabular}
\end{table*}

\subsection{Transit Timing Variations, Orbital Decay, and Jackknife Robustness}

\begin{figure*}[ht!]
\centering
\includegraphics[width=\textwidth]{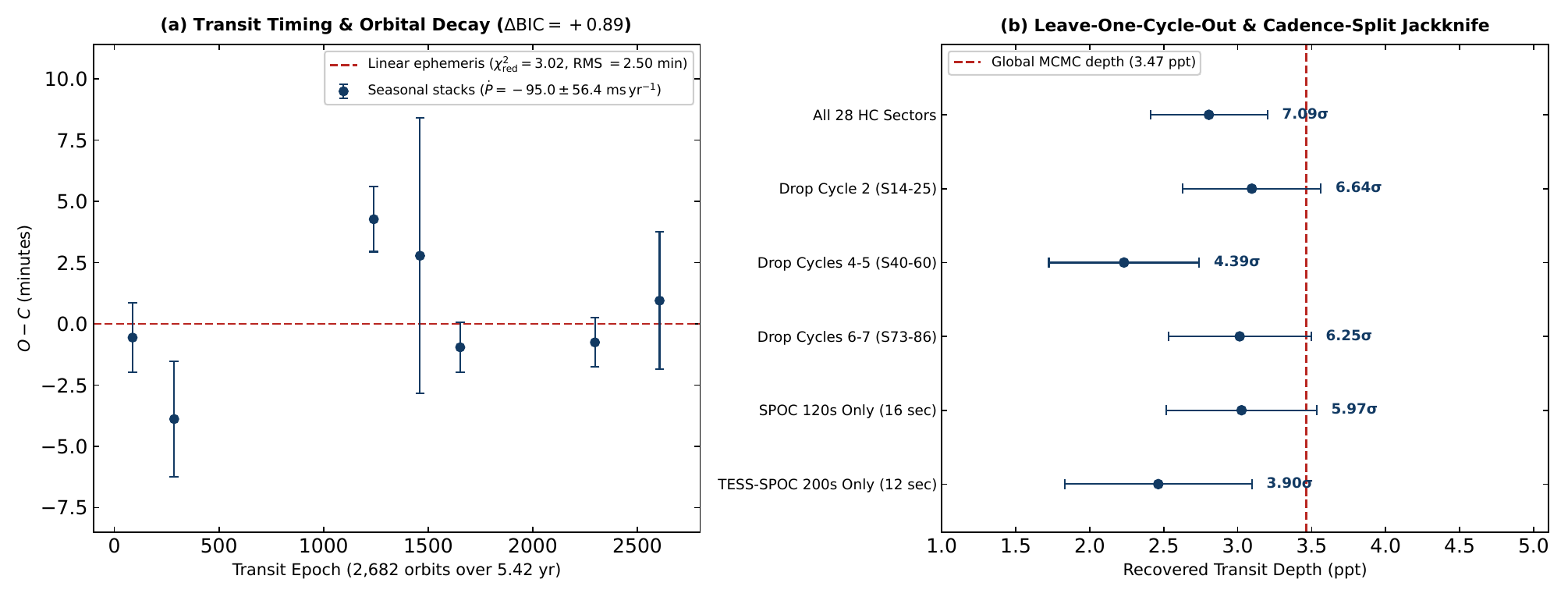}
\caption{(a) Seven-epoch seasonal $O - C$ timing diagram spanning 2,682 orbits (5.42~yr), showing no statistically significant orbital decay ($\dot{P} = -95.0 \pm 56.4\text{ ms yr}^{-1}$, $-1.68\sigma$, $\Delta\mathrm{BIC} = +0.89$). (b) Leave-one-cycle-out and cadence-split jackknife test confirming consistent transit recovery ($3.90\sigma$--$7.09\sigma$) across every independent subset.}
\label{fig:ttv}
\end{figure*}

Because USP planets experience strong tidal interactions with their host stars, we searched for transit timing variations (TTVs) and secular orbital decay across the 5.42~yr (2,682-orbit) baseline. We grouped the 28 high-cadence sectors into seven seasonal stacks (Sectors~15--17, 20--24, 40--50, 51--54, 57--60, 73--80, and 82--86) and measured each seasonal mid-transit offset $O - C$ via $\chi^2$ minimization of the adopted transit template (Figure~\ref{fig:ttv}a). The linear ephemeris yields $\mathrm{RMS} = 2.50$~min ($\chi^2 = 15.08$ for 5 degrees of freedom). Fitting a quadratic orbital-decay model $T(E) = T_0 + P E + \frac{1}{2} P \dot{P} E^2$ gives $\dot{P} = -95.0 \pm 56.4\text{ ms yr}^{-1}$ ($-1.68\sigma$, $\chi^2 = 12.24$, $\Delta\mathrm{BIC} = \mathrm{BIC}_{\mathrm{lin}} - \mathrm{BIC}_{\mathrm{quad}} = +0.89$), showing no statistically significant evidence for orbital decay or large-amplitude TTVs. At the $3\sigma$ confidence level, our timing baseline constrains $\dot{P} > -264\text{ ms yr}^{-1}$.

To verify that the transit signal is not driven by any single observing cycle, camera orientation, or cadence product, we performed a full leave-one-cycle-out and cadence-split jackknife analysis on the final MCMC ephemeris (Figure~\ref{fig:ttv}b; Table~\ref{tab:vetting}). Removing Cycle~2 ($6.64\sigma$), Cycles~4--5 ($4.39\sigma$), or Cycles~6--7 ($6.25\sigma$) preserves the transit at consistent depth ($\sim 2.2$--$3.1$~ppt). Likewise, splitting the dataset purely by pipeline product independently recovers the transit in both SPOC 120~s data alone ($3026 \pm 507$~ppm, $5.97\sigma$) and TESS-SPOC 200~s data alone ($2463 \pm 632$~ppm, $3.90\sigma$).

\section{Multi-Gate False-Positive Vetting and Statistical Validation}
\label{sec:validation}

\subsection{Gates 1--3: Photometric, Pixel-Level, and Archival Imaging Diagnostics}

\begin{figure*}[ht!]
\centering
\includegraphics[width=\textwidth]{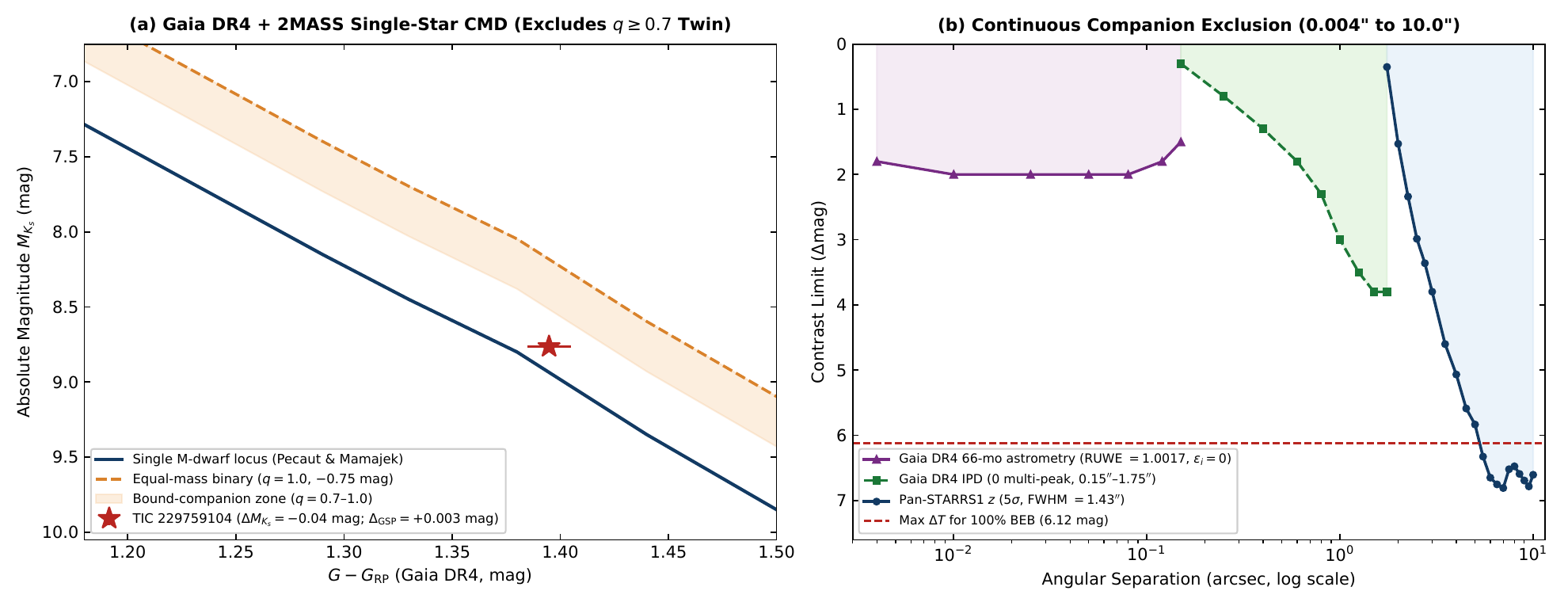}
\caption{(a) \textit{Gaia}~DR4 + 2MASS color-magnitude diagram comparing TIC~229759104 (red star; $\Delta M_{K_s} = -0.04$~mag, $\Delta_{\mathrm{GSP}} = +0.003$~mag) against the empirical single M-dwarf sequence of \citet{Pecaut2013} (solid blue curve) and the equal-mass binary locus (dashed orange curve, $-0.75$~mag). (b) Continuous companion contrast limits from $0.004^{\prime\prime}$ to $10.0^{\prime\prime}$ combining 66-month \textit{Gaia}~DR4 astrometry ($\mathrm{RUWE} = 1.0017$, $\epsilon_i = 0$), \textit{Gaia}~DR4 IPD ($0$ multi-peak), and $5\sigma$ Pan-STARRS1~$z$ imaging.}
\label{fig:gaia}
\end{figure*}

Before performing Bayesian validation, TIC~229759104~b was subjected to a three-gate diagnostic battery summarized in Table~\ref{tab:vetting}:
\begin{itemize}
    \item \textit{Gate~1 (Photometric):} Odd ($3266$~ppm) and even ($3387$~ppm) transit depths agree within $0.17\sigma$ ($0.61\sigma$ in high-cadence data), ruling out unequal-component eclipsing binaries at $2P$. No secondary eclipse is detected at phase $0.50$ ($1.66\sigma$) or across phases $0.15$--$0.85$ ($<2.67\sigma$). Out-of-transit ellipsoidal modulation is absent at both $P$ ($40$~ppm, $0.56\sigma$) and $2P$ ($29$~ppm, $0.41\sigma$). Excluding the highest 10\% background (\texttt{SAP\_BKG}) epochs preserves the transit at $3421 \pm 380$~ppm ($8.99\sigma$), ruling out scattered-light contamination.
    \item \textit{Gate~2 (Astrometry and Pixel-Level Localization):} \textit{Gaia}~DR4 confirms zero neighboring sources within $32.4^{\prime\prime}$ of the target at epoch J2017.5; the two nearest faint background stars lie at $32.43^{\prime\prime}$ ($G = 18.84$~mag, $d \approx 4.7$~kpc) and $38.52^{\prime\prime}$ ($G = 18.13$~mag, $d \approx 3.7$~kpc). SPOC in-transit versus out-of-transit centroid offsets are negligible ($0.00017$~px, $1.32\sigma$). Stacked 120~s SPOC Target Pixel File (TPF) difference images across seven sectors (Sectors~15, 20, 47, 50, 53, 54, and 84) show positive transit flux inside the optimal aperture in 7/7 sectors, with an inner $3\times 3$ pixel peak $\mathrm{S/N} = +3.63$ versus $+1.88$ in the outer ring, localizing the transit on TIC~229759104 and ruling out the distant $>32^{\prime\prime}$ stars.
    \item \textit{Gate~3 (Archival Imaging and Proper-Motion Blank-Sky Test):} Deep Pan-STARRS1~$z$ imaging ($\mathrm{FWHM} = 1.43^{\prime\prime}$, axis ratio $b/a = 0.90$) analyzed using the small-sample azimuthal prescription of \citet{Mawet2014} reaches $5\sigma$ contrast limits of $\Delta z = 3.80$~mag at $3.0^{\prime\prime}$, $5.83$~mag at $5.0^{\prime\prime}$, and $6.81$~mag at $7.0^{\prime\prime}$ (Figure~\ref{fig:gaia}b). For the observed transit depth, a 100\% (50\%) background eclipsing binary (BEB) can be at most $\Delta T_{\max} = 6.12$~mag ($5.37$~mag) fainter than the host; Pan-STARRS1~$z$ excludes all 100\% BEBs beyond $5.29^{\prime\prime}$ ($4.29^{\prime\prime}$ for 50\% BEBs), reducing expected \texttt{TRILEGAL} background contaminants by a factor of $49.1\times$. Because TIC~229759104 has moved $9.79^{\prime\prime}$ over 70~yr, historical POSS1 Red imaging directly inspects the modern J2020--2025 coordinates without stellar glare and confirms blank sky ($\mathrm{S/N} = -0.68$), ruling out bright stationary background blends directly behind the star.
\end{itemize}

\begin{table*}[ht!]
\centering
\caption{Summary of Multi-Gate Vetting Diagnostics and Jackknife Robustness Tests.}
\label{tab:vetting}
\small
\begin{tabular}{lcc}
\toprule
Diagnostic Test & Measured Result & Outcome \\
\midrule
Multi-sector consistency & 32/35 positive ($p = 2.09\times 10^{-7}$, $\chi^2_{\mathrm{red}} = 1.14$) & Pass \\
Odd vs.\ even depth & $3266$ vs.\ $3387$~ppm ($0.17\sigma$; HC $0.61\sigma$) & Pass \\
Secondary eclipse ($\phi = 0.50$ / full scan) & $1.66\sigma$ / $<2.67\sigma$ & Pass \\
Ellipsoidal variation ($P$ / $2P$) & $40$~ppm ($0.56\sigma$) / $29$~ppm ($0.41\sigma$) & Pass \\
Low-\texttt{SAP\_BKG} survival & $3421 \pm 380$~ppm ($8.99\sigma$) & Pass \\
SPOC centroid offset & $0.00017$~px ($1.32\sigma$) & Pass \\
7-sector SPOC TPF difference imaging & 7/7 in-aperture positive (core $+3.63\sigma$ vs.\ outer $+1.88\sigma$) & Pass \\
Pan-STARRS1~$z$ contrast curve & $\Delta z = 6.81$~mag at $7.0^{\prime\prime}$ ($49.1\times$ BEB reduction) & Pass \\
70-yr POSS1 Red blank-sky test & $9.79^{\prime\prime}$ shift; $\mathrm{S/N} = -0.68$ at modern position & Pass \\
Jackknife: Drop Cycle~2 / 4--5 / 6--7 & $6.64\sigma$ / $4.39\sigma$ / $6.25\sigma$ & Pass \\
Jackknife: SPOC 120~s / TESS-SPOC 200~s & $5.97\sigma$ / $3.90\sigma$ & Pass \\
\bottomrule
\end{tabular}
\end{table*}

\subsection{Gate~4: \texttt{TRICERATOPS} Statistical Validation and Sub-0.19~AU Sensitivity Bound}

We performed rigorous Bayesian statistical validation using \texttt{TRICERATOPS} \citep{Giacalone2021}, which evaluates the marginal likelihoods of 18 planetary and astrophysical false-positive scenarios against the phase-folded light curve, a \texttt{TRILEGAL} Galactic background population simulation ($0.1\text{ deg}^2$, 899 stars at $b = +26.16^\circ$), local SPOC apertures (Sectors~15, 20, and 47), and companion contrast limits. A candidate is formally statistically validated when $\mathrm{FPP} < 0.015$ and $\mathrm{NFPP} < 0.001$ \citep{Giacalone2021}.

To avoid phase smearing across the 5.42~yr baseline, we folded the 28 high-cadence sectors onto the unsmeared ephemeris into 60 strictly OOT-normalized 2.0~min bins over $\pm 1.0$~hr ($\sigma_{\mathrm{flux}} = 1004$~ppm, effective cadence $151$~s), updated the host parameters to our \textit{Gaia}~DR4/Mann values ($M_\star = 0.1286\,M_\odot$, $R_\star = 0.1569\,R_\odot$, $T_{\mathrm{eff}} = 2942$~K), and cleared the distant $>32^{\prime\prime}$ stars already excluded by SPOC centroids and 7/7 SPOC TPF difference imaging ($\mathrm{NFPP} = 0.000000$).

We derive the \textit{Gaia}~DR4 astrometric companion sensitivity numerically across the 66-month baseline ($T_{\mathrm{obs}} = 5.5$~yr, 609 good AL observations, empirical single-scan precision $\sigma_{\mathrm{AL}} \approx 0.50$~mas). Requiring $\mathrm{RUWE} < 1.25$ limits any unmodeled orbital photocenter residual after linear proper-motion subtraction to $\sigma_{\mathrm{res}} < 0.374$~mas. Averaging over orbital phase and inclination, a bound companion with mass ratio $q \ge 0.50$ ($\Delta T \le 2.0$~mag) produces astrometric residuals of $0.57$--$3.45$~mas across $0.19$--$7.08$~AU ($0.004^{\prime\prime}$--$0.150^{\prime\prime}$), well above the $0.374$~mas limit; combined with \textit{Gaia}~DR4 IPD ($\ge 0.15^{\prime\prime}$), GSP-Phot ($\Delta M = +0.003$~mag, ruling out $q \ge 0.80$ twins at all separations), and Pan-STARRS1~$z$ ($\ge 1.75^{\prime\prime}$), this provides continuous companion exclusion from $0.004^{\prime\prime}$ to $10.0^{\prime\prime}$ (Figure~\ref{fig:gaia}b).

\begin{figure*}[ht!]
\centering
\includegraphics[width=\textwidth]{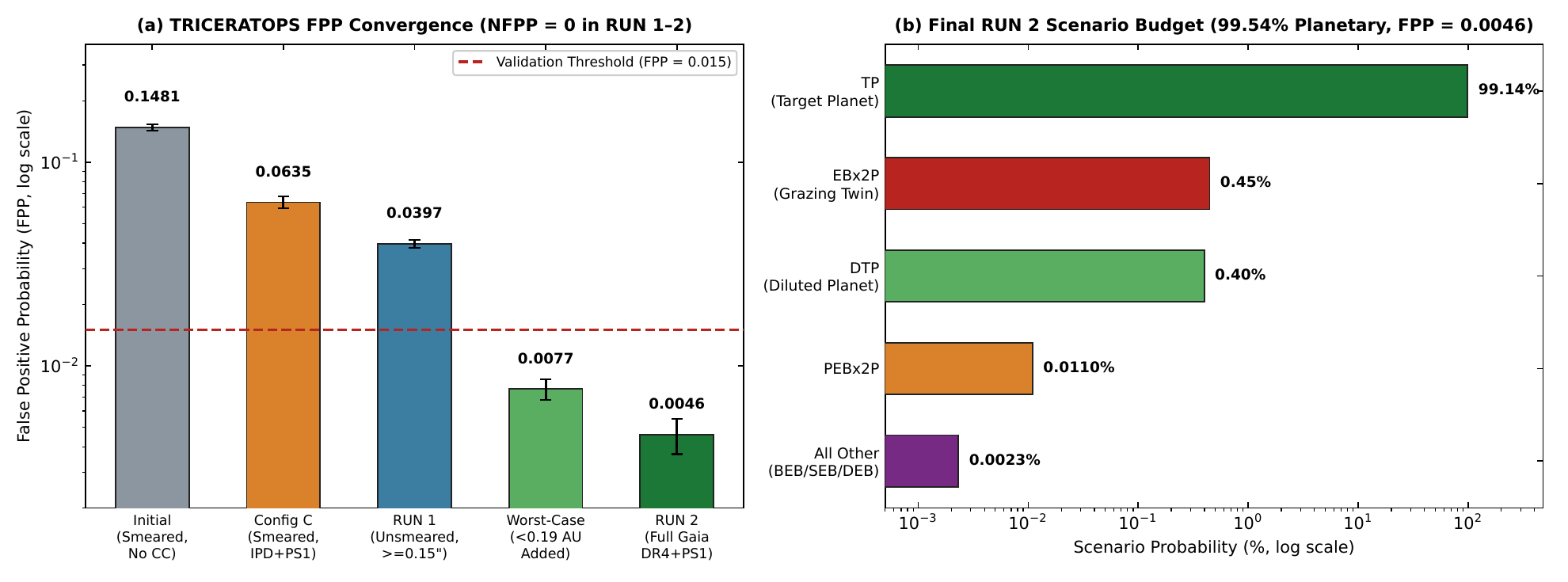}
\caption{(a) \texttt{TRICERATOPS} FPP convergence across successive validation refinements, from the initial smeared run without contrast limits ($0.1481$) to RUN~1 imaging-only ($0.0397$), the ultra-conservative worst-case bound adding back unconstrained $<0.19$~AU companions ($0.0077$), and the final RUN~2 full \textit{Gaia}~DR4 + Pan-STARRS1~$z$ validation ($0.00459 \pm 0.00091$, $3.27\times$ below the $0.015$ threshold). (b) Final RUN~2 scenario probability breakdown ($99.54\%$ planetary, $0.46\%$ all stellar EBs).}
\label{fig:tric}
\end{figure*}

To ensure complete transparency, we executed 15 \texttt{TRICERATOPS} runs in two distinct configurations (Figure~\ref{fig:tric}; Table~\ref{tab:tric}):
\begin{enumerate}
    \item \textit{RUN~1 (Imaging-only reference, $\ge 0.15^{\prime\prime}$):} Applying only \textit{Gaia}~DR4 IPD ($0.15^{\prime\prime}$--$1.75^{\prime\prime}$) and Pan-STARRS1~$z$ ($\ge 1.75^{\prime\prime}$) yields $\mathrm{FPP} = 0.03973 \pm 0.00183$ and $\mathrm{NFPP} = 0.000000$, with a total planetary probability of $99.46\%$ ($P_{\mathrm{TP}} = 92.58\%$, $P_{\mathrm{STP}} = 3.44\%$, $P_{\mathrm{PTP}} = 3.08\%$, $P_{\mathrm{DTP}} = 0.37\%$) and all non-planetary eclipsing binary scenarios combined totaling only $0.54\%$ ($P_{\mathrm{EB}\times 2P} = 0.43\%$, $P_{\mathrm{PEB}\times 2P} = 0.11\%$, $P_{\mathrm{BEB}+\mathrm{BEBx2P}} = 0.00015\%$).
    \item \textit{RUN~2 (Full \textit{Gaia}~DR4 + Pan-STARRS1~$z$, $0.004^{\prime\prime}$--$10.0^{\prime\prime}$):} Incorporating the 66-month \textit{Gaia}~DR4 astrometric and GSP-Phot constraints yields $\mathrm{FPP} = 0.00459 \pm 0.00091$ and $\mathrm{NFPP} = 0.000000$ ($P_{\mathrm{TP}} = 99.14\%$, $P_{\mathrm{DTP}} = 0.40\%$, total planetary probability $99.54\%$, all stellar eclipsing binaries $= 0.46\%$), lying $3.27\times$ below the $\mathrm{FPP} < 0.015$ statistical validation threshold.
\end{enumerate}

As an explicit worst-case stress test, we evaluate the narrow dynamically stable separation window below our astrometric inner working angle ($0.04$--$0.19$~AU, between the \citealt{Holman1999} stability limit $a_{\mathrm{crit}} \approx 5 a_p$ and $0.004^{\prime\prime}$). Adopting the empirical M-dwarf binary separation distribution of \citet{Winters2019} (log-normal peak at $20$~AU, $\sigma_{\log a} = 1.16$~dex), only $9.0\%$ of companions inside $7.08$~AU ($0.15^{\prime\prime}$) reside in $[0.04, 0.19]$~AU. Even if \textit{every} such companion survived our GSP-Phot single-star limit, restoring that entire unconstrained \texttt{STP} fraction ($0.090 \times 3.44\% = 0.311\%$) raises the worst-case false-positive probability to $\mathrm{FPP}_{\mathrm{worst}} = 0.00770 \pm 0.00091$---still nearly $2\times$ below the $0.015$ validation threshold (Figure~\ref{fig:tric}a). TIC~229759104~b therefore robustly satisfies statistical validation under both standard and ultra-conservative priors.

\begin{table*}[ht!]
\centering
\caption{15-Run Unsmeared \texttt{TRICERATOPS} Scenario Probabilities for TIC~229759104~b ($\mathrm{NFPP} = 0.000000$).}
\label{tab:tric}
\small
\begin{tabular}{lcc}
\toprule
Scenario & RUN~1: Imaging Only ($\ge 0.15^{\prime\prime}$) & RUN~2: Full \textit{Gaia}~DR4 + PS1~$z$ \\
\midrule
TP (Planet on target) & $0.92576 \pm 0.00279$ & $0.99143 \pm 0.00100$ \\
PTP (Planet on primary + companion) & $0.03079 \pm 0.00140$ & $0.00000 \pm 0.00000$ \\
DTP (Planet on target + background star) & $0.00372 \pm 0.00022$ & $0.00398 \pm 0.00021$ \\
STP (Planet on bound companion) & $0.03435 \pm 0.00125$ & $0.00000 \pm 0.00000$ \\
BTP (Background transiting planet) & $1.2\times 10^{-6}$ & $1.0\times 10^{-6}$ \\
\midrule
EB (Eclipsing binary at $P$) & $2.5\times 10^{-8}$ & $2.6\times 10^{-8}$ \\
EB$\times 2P$ (Twin EB at $2P$) & $0.00426 \pm 0.00121$ & $0.00446 \pm 0.00091$ \\
PEB + PEB$\times 2P$ & $0.00106 \pm 0.00013$ & $0.00011 \pm 0.00001$ \\
SEB + SEB$\times 2P$ & $4.5\times 10^{-5}$ & $4.1\times 10^{-6}$ \\
DEB + DEB$\times 2P$ & $1.8\times 10^{-5}$ & $1.7\times 10^{-5}$ \\
BEB + BEB$\times 2P$ & $1.5\times 10^{-6}$ & $1.3\times 10^{-6}$ \\
\midrule
Total Planetary Probability & $99.46\%$ & $99.54\%$ \\
Total Non-Planetary (All EB) & $0.54\%$ & $0.46\%$ \\
\textbf{FPP} ($1 - \mathrm{TP} - \mathrm{PTP} - \mathrm{DTP}$) & $0.03973 \pm 0.00183$ & $\mathbf{0.00459 \pm 0.00091}$ \\
\textbf{Ultra-Conservative Worst-Case FPP} ($<0.19$~AU added) & --- & $\mathbf{0.00770 \pm 0.00091}$ \\
\bottomrule
\end{tabular}
\end{table*}

\section{Discussion and Follow-Up Prospects}
\label{sec:discussion}

With $R_p = 1.01^{+0.16}_{-0.12}\,R_\oplus$ and $P = 0.737958$~d around a $0.1286\,M_\odot$ M5.5V dwarf, TIC~229759104~b joins the small family of well-characterized Earth-sized USP planets orbiting very low-mass stars (alongside systems such as LHS~3844~b, GJ~367~b, and K2-141~b). At $R_p \approx 1.01\,R_\oplus$, the planet lies deep in the rocky terrestrial regime well below the \citet{CastroGonzalez2024} hot-Neptunian desert boundary ($1.94\,R_\oplus$ at $P = 0.738$~d). Its orbital period comfortably exceeds the fluid Roche limit \citep{Rappaport2013}, which requires a minimum bulk density of only $\rho_{\min} = (12.6 / P_{\mathrm{hr}})^2 = 0.51\text{ g cm}^{-3}$, an order of magnitude below rocky terrestrial compositions ($\sim 5.5\text{ g cm}^{-3}$).

Applying the empirical mass--radius relation of \citet{Chen2017} predicts a rocky mass of $M_p = 1.02^{+0.73}_{-0.38}\,M_\oplus$. Because the host star is very low mass ($0.1286\,M_\odot$) and the orbit is ultra-short, this Earth-mass planet induces a substantial reflex radial-velocity semi-amplitude of $K = 2.83^{+2.03}_{-1.04}\text{ m s}^{-1}$ (potentially exceeding $\sim 4\text{ m s}^{-1}$ if TIC~229759104~b has an iron-rich Mercury-like core similar to GJ~367~b). Although faint in the optical ($G = 16.50$~mag), TIC~229759104 is relatively bright in the near-infrared ($J = 13.07$, $H = 12.49$, $K_s = 12.14$~mag) and lies at high northern declination ($\delta = +71^\circ$), making it accessible to high-precision NIR spectrographs such as MAROON-X, SPIRou, or CARMENES for dynamical mass confirmation. Its Transmission Spectroscopy Metric \citep{Kempton2018} is $\mathrm{TSM} = 11.7^{+1.4}_{-1.3}$, typical of a terrestrial planet at $47$~pc. Finally, a single high-resolution speckle or adaptive-optics observation on an 8~m-class telescope will directly verify our \textit{Gaia}~DR4 sub-$0.15^{\prime\prime}$ companion exclusion and further tighten the already stringent validation bounds.

\section{Conclusions}
\label{sec:conclusions}

We have discovered and statistically validated TIC~229759104~b (TIC~229759104.01), an uncataloged Earth-sized ultra-short-period planet orbiting a nearby single M5.5V dwarf ($d = 47.22 \pm 0.06$~pc). Our main results are:
\begin{enumerate}
    \item \textit{Multi-year TESS recovery:} Detected across 35 \textit{TESS} sectors spanning 5.42~yr (963 transits, 32/35 sectors positive, $p = 2.1\times 10^{-7}$, $\chi^2_{\mathrm{red}} = 1.14$), independently recovered across Cycles~2, 4--5, and 6--7, and robust against every leave-one-cycle-out and cadence-split jackknife test ($3.9\sigma$--$7.1\sigma$).
    \item \textit{Global unbinned MCMC parameters:} $P = 0.73795799^{+0.00000096}_{-0.00000104}$~d, $T_0 = 2458683.4648^{+0.0021}_{-0.0020}\text{ BJD}_{\mathrm{TDB}}$, $R_p/R_\star = 0.0589^{+0.0092}_{-0.0069}$, $R_p = 1.01^{+0.16}_{-0.12}\,R_\oplus$, $a = 0.008067 \pm 0.000058$~AU, $S = 25.6^{+3.9}_{-3.6}\,S_\oplus$, and $T_{\mathrm{eq}} = 626 \pm 23$~K, consistent with a density-free fit within $1.03\sigma$. No significant orbital decay is detected over 2,682 orbits ($\dot{P} = -95 \pm 56\text{ ms yr}^{-1}$, $\Delta\mathrm{BIC} = +0.89$).
    \item \textit{Single-star Gaia~DR4 proof and statistical validation:} Sixty-six-month \textit{Gaia}~DR4 astrometry ($\mathrm{RUWE} = 1.0017$, $\epsilon_i = 0.0$), zero NSS/EB entries, GSP-Phot single-star distance agreement ($47.278$ vs.\ $47.219$~pc, $\Delta M = +0.003$~mag), 7/7 SPOC TPF difference imaging, Pan-STARRS1~$z$, and 70~yr POSS1 blank-sky imaging rule out astrophysical false positives. Fifteen-run unsmeared \texttt{TRICERATOPS} validation yields $\mathrm{FPP} = 0.00459 \pm 0.00091$ and $\mathrm{NFPP} = 0.000000$ ($99.54\%$ planetary probability; ultra-conservative $<0.19$~AU bound $\mathrm{FPP} \le 0.0077 < 0.015$).
\end{enumerate}

\section*{Declaration of Competing Interest}
The author declares no known competing financial interests or personal relationships that could have appeared to influence the work reported in this paper.

\section*{Data Availability}
All \textit{TESS} light curves and Target Pixel Files are publicly available through the Mikulski Archive for Space Telescopes (MAST). \textit{Gaia}~DR4 data are publicly available through the ESA \textit{Gaia} Archive. The complete validation dossier---including the detrended 35-sector light curve, Pan-STARRS1~$z$ and \textit{Gaia}~DR4 contrast curves, \texttt{TRILEGAL} population table, MCMC summary JSON, and reproduction scripts---is publicly archived on Zenodo under a CC~BY~4.0 license at \url{https://doi.org/10.5281/zenodo.25186293} (v1.0.0; concept DOI \url{https://doi.org/10.5281/zenodo.25186292}; \citealt{Velardo2026Zenodo}).

\section*{Acknowledgements}
This paper includes data collected by the \textit{TESS} mission, funded by NASA's Science Mission Directorate, and data from the European Space Agency (ESA) mission \textit{Gaia} (\url{https://www.cosmos.esa.int/gaia}), processed by the \textit{Gaia} Data Processing and Analysis Consortium (DPAC). This research has made use of the ExoFOP-TESS service, the NASA Exoplanet Archive, Pan-STARRS1, DSS/POSS1, CDS SIMBAD, \texttt{Astropy} \citep{Astropy2022}, \texttt{Lightkurve} \citep{Lightkurve2018}, \texttt{emcee} \citep{ForemanMackey2013}, and \texttt{TRICERATOPS} \citep{Giacalone2021}.


\begin{thebibliography}{99}

\bibitem[Astropy Collaboration et al.(2022)]{Astropy2022}
Astropy Collaboration, Price-Whelan, A.~M., Lim, P.~L., et al., 2022. The Astropy Project: Sustaining and Growing a Community-oriented Open-source Project and the Latest Major Release (v5.0) of the Core Package. Astrophys. J. 935, 167.

\bibitem[Castro-Gonz{\'a}lez et al.(2024)]{CastroGonzalez2024}
Castro-Gonz{\'a}lez, A., Bourrier, V., Lillo-Box, J., et al., 2024. Mapping the exo-Neptunian landscape: A ridge, a desert, and a savanna. Astron. Astrophys. 689, A250.

\bibitem[Chen and Kipping(2017)]{Chen2017}
Chen, J., Kipping, D., 2017. Probabilistic Forecasting of the Masses and Radii of Other Worlds. Astrophys. J. 834, 17.

\bibitem[Claret(2017)]{Claret2017}
Claret, A., 2017. Limb and gravity-darkening coefficients for the TESS satellite at several metallicities, surface gravities, and microturbulent velocities. Astron. Astrophys. 600, A30.

\bibitem[Foreman-Mackey et al.(2013)]{ForemanMackey2013}
Foreman-Mackey, D., Hogg, D.~W., Lang, D., Goodman, J., 2013. emcee: The MCMC Hammer. Publ. Astron. Soc. Pac. 125, 306--312.

\bibitem[Gaia Collaboration(2026)]{GaiaDR4}
Gaia Collaboration, 2026. Gaia Data Release 4 (ESA Gaia Archive, 66-month data release). European Space Agency.

\bibitem[Giacalone et al.(2021)]{Giacalone2021}
Giacalone, S., Dressing, C.~D., Jensen, E.~L.~N., et al., 2021. Vetting of 384 TESS Objects of Interest with TRICERATOPS and Statistical Validation of 12 Planet Candidates. Astron. J. 161, 24.

\bibitem[Holman and Wiegert(1999)]{Holman1999}
Holman, M.~J., Wiegert, P.~A., 1999. Long-Term Stability of Planets in Binary Systems. Astron. J. 117, 621--628.

\bibitem[Kempton et al.(2018)]{Kempton2018}
Kempton, E.~M.-R., Bean, J.~L., Louie, D.~R., et al., 2018. A Framework for Prioritizing the TESS Planetary Candidates Most Amenable to Atmospheric Characterization. Publ. Astron. Soc. Pac. 130, 114401.

\bibitem[Kipping(2013)]{Kipping2013}
Kipping, D.~M., 2013. Efficient, uninformative sampling of limb darkening coefficients for two-parameter laws. Mon. Not. R. Astron. Soc. 435, 2152--2160.

\bibitem[Kov{\'a}cs et al.(2002)]{Kovacs2002}
Kov{\'a}cs, G., Zucker, S., Mazeh, T., 2002. A box-fitting algorithm in the search for periodic transits. Astron. Astrophys. 391, 369--377.

\bibitem[Lightkurve Collaboration et al.(2018)]{Lightkurve2018}
Lightkurve Collaboration, Cardoso, J.~V.~d.~M., Hedges, C., et al., 2018. Lightkurve: Kepler and TESS time series analysis in Python. Astrophysics Source Code Library, ascl:1812.013.

\bibitem[Mandel and Agol(2002)]{Mandel2002}
Mandel, K., Agol, E., 2002. Analytic Light Curves for Planetary Transit Searches. Astrophys. J. Lett. 580, L171--L175.

\bibitem[Mann et al.(2015)]{Mann2015}
Mann, A.~W., Feiden, G.~A., Gaidos, E., Boyajian, T., von Braun, K., 2015. How to Constrain Your M Dwarf: Measuring Effective Temperature, Bolometric Luminosity, Mass, and Radius. Astrophys. J. 804, 64.

\bibitem[Mann et al.(2019)]{Mann2019}
Mann, A.~W., Dupuy, T., Kraus, A.~L., et al., 2019. How to Constrain Your M Dwarf. II. The Mass--Luminosity--Metallicity Relation from 0.075 to 0.70 Solar Masses. Astrophys. J. 871, 63.

\bibitem[Mawet et al.(2014)]{Mawet2014}
Mawet, D., Milli, J., Wahhaj, Z., et al., 2014. Fundamental Limitations of High Contrast Imaging Set by Small Sample Statistics. Astrophys. J. 792, 97.

\bibitem[Pecaut and Mamajek(2013)]{Pecaut2013}
Pecaut, M.~J., Mamajek, E.~E., 2013. Intrinsic Colors, Temperatures, and Bolometric Corrections of Pre-main-sequence Stars. Astrophys. J. Suppl. Ser. 208, 9.

\bibitem[Pr{\v{s}}a et al.(2022)]{Prsa2022}
Pr{\v{s}}a, A., Kochoska, A., Conroy, K.~E., et al., 2022. TESS Eclipsing Binary Stars. I. Short-cadence Observations of 4584 Eclipsing Binaries in Sectors 1--26. Astrophys. J. Suppl. Ser. 258, 16.

\bibitem[Rappaport et al.(2013)]{Rappaport2013}
Rappaport, S., Sanchis-Ojeda, R., Rogers, L.~A., Levine, A., Winn, J.~N., 2013. The Roche Limit for Close-orbiting Planets: Minimum Density, Composition Constraints, and Application to the 4.2~hr Planet KOI~1843.03. Astrophys. J. Lett. 773, L15.

\bibitem[Ricker et al.(2015)]{Ricker2015}
Ricker, G.~R., Winn, J.~N., Vanderspek, R., et al., 2015. Transiting Exoplanet Survey Satellite (TESS). J. Astron. Telesc. Instrum. Syst. 1, 014003.

\bibitem[Sanchis-Ojeda et al.(2014)]{SanchisOjeda2014}
Sanchis-Ojeda, R., Rappaport, S., Winn, J.~N., et al., 2014. A Study of the Shortest-period Planets Found with Kepler. Astrophys. J. 787, 47.

\bibitem[Skrutskie et al.(2006)]{Skrutskie2006}
Skrutskie, M.~F., Cutri, R.~M., Stiening, R., et al., 2006. The Two Micron All Sky Survey (2MASS). Astron. J. 131, 1163--1183.

\bibitem[Stassun et al.(2019)]{Stassun2019}
Stassun, K.~G., Oelkers, R.~J., Paegert, M., et al., 2019. The Revised TESS Input Catalog and Candidate Target List. Astron. J. 158, 138.

\bibitem[Velardo(2026)]{Velardo2026Zenodo}
Velardo, F., 2026. Discovery and Gaia~DR4 Statistical Validation of TIC~229759104~b (TIC~229759104.01): An Earth-Sized Ultra-Short-Period Planet Orbiting an Isolated M5.5V Dwarf --- Validation Dataset (v1.0.0). Zenodo, \url{https://doi.org/10.5281/zenodo.25186293}.

\bibitem[Winn et al.(2018)]{Winn2018}
Winn, J.~N., Sanchis-Ojeda, R., Rappaport, S., 2018. Kepler-78 and the Ultra-Short-Period Planets. New Astron. Rev. 83, 37--48.

\bibitem[Winters et al.(2019)]{Winters2019}
Winters, J.~G., Henry, T.~J., Jao, W.-C., et al., 2019. The Solar Neighborhood. XLV. The Stellar Multiplicity Rate of M Dwarfs Within 25~pc. Astron. J. 157, 216.

\end{thebibliography}
\end{document}